\documentclass[aps,prl,twocolumn,superscriptaddress,amsmath,amssymb,longbibliography]{revtex4-2}

\usepackage{graphicx}
\usepackage{bm}
\usepackage{hyperref}

\makeatletter\begin{document}

\title{One Melting Scenario, Different Manifestations: \\
KTHNY in Two-Dimensional Star Polymers}

\author{Reyhaneh A. Farimani}
\email{reyhaneh.afghahi.farimani@univie.ac.at}
\affiliation{Faculty of Physics, University of Vienna, Boltzmanngasse 5, 1090 Vienna, Austria}

\author{Christos N. Likos}
\affiliation{Faculty of Physics, University of Vienna, Boltzmanngasse 5, 1090 Vienna, Austria}

\begin{abstract}
We consider a model system of two-dimensional ultrasoft star polymers
interacting by realistic effective pair potentials, which displays
crystallization and reentrant melting upon increasing the density. We
establish the validity of two-step continuous melting with a robust
hexatic phase across the full attraction range. In the reentrant region,
the hexatic phase broadens, tracking the density scale of defect
proliferation. The KTHNY-predicted cusp of the hexatic orientational
correlation function exponent follows a square-root law with the density
deviation from the transition value on both sides of the liquid--hexatic
transition, while the density slopes of the initial couplings set its
nonuniversal amplitude.
\end{abstract}

\maketitle

Phase transitions are among the most common and intriguing phenomena,
yet they remain some of the most challenging to understand.
Fluctuations and symmetry are central to the modern theory
of phase transitions~\cite{goldenfeld2018lectures},
the role of the former being strongly tied to dimensionality. In two
dimensions, long-wavelength fluctuations suppress true long-range
translational order in crystals, while bond-orientational order can
remain long ranged~\cite{Mermin1968,NelsonHalperin1979}.
Topological defects, which determine the strength and order of
crystalline materials, can also arise in equilibrium as excitations
driven by thermal fluctuations ~\cite{nelson2002defects}.
In two dimensions, these defects are relatively easy to create and annihilate
and they play a crucial role in the
melting of two-dimensional materials ~\cite{Kosterlitz1973,HalperinNelson1978,NelsonHalperin1979,Young1979}.
In the Kosterlitz--Thouless--Halperin--Nelson--Young
(KTHNY) theory, the unbinding of dislocation pairs first melts the solid
into an intermediate phase, known as the hexatic phase,
which exhibits short-range translational order, quasi-long-range
orientational order, and a vanishing shear modulus. The subsequent
unbinding of disclination pairs then yields the isotropic
liquid ~\cite{Kosterlitz1973, nelson2002defects}.
Furthermore, the solid phase in two dimensions,
while exhibiting long-range orientational order and a finite shear modulus,
lacks true long-range translational order and instead displays
quasi-long-range translational order.
Consequently, two-dimensional melting includes low-temperature phases, in which 
algebraically decaying correlations display critical exponents that vary continuously with temperature ~\cite{nelson2002defects}.
The KTHNY theory predicts that the melting of a two-dimensional solid
occurs via two continuous phase transitions; this melting scenario has been shown to materialize for long-range interactions caused by
magnetic dipoles~\cite{lin:pre:2006,gribova:jcp:2011,zahn:prl:2000,gruenberg:prl:2004,keim:pre:2007} as well as for other soft spheres in two dimensions~\cite{han:pre:2008,prestipino:prl:2011,peng:prl:2010}. Alternative melting scenarios
have also been observed for steep interaction potentials, including a single first-order phase transition
mediated by the formation of grain boundaries~\cite{Chui1983}, 
first order liquid--hexatic and hexatic--solid 
transitions~\cite{bladon:prl:1995,marcus:prl:1996}
or a
combination of a continuous solid--hexatic transition followed by a
first-order hexatic--liquid transition~\cite{BernardKrauth2011}.
Recent simulations and experiments indicate that the form of the
interparticle potential, particle shape, and thermodynamic conditions
at the melting point all influence the melting
pathway~\cite{KapferKrauth2015,Zu2016,Anderson2017,Thorneywork2017}.

The role of attraction in two-dimensional melting has been investigated
primarily by tuning the attraction strength through temperature. For example,
Li and Pica Ciamarra studied Lennard-Jones particles and attractive polygons and
concluded that attraction universally suppresses the hexatic phase and
promotes a discontinuous transition, which they attributed to a reduction
of the dislocation core energy at low temperature~\cite{LiCiamarra2020}.
Similarly, Toledano \textit{et al.}, comparing Lennard-Jones, Morse, and purely
repulsive truncated Morse potentials, found that the nature of the
hexatic--liquid transition depends on the defect densities, with melting proceeding either via defect
unbinding or via grain-boundary formation~\cite{Toledano2021}. While these studies provide valuable insights into the mechanisms of
two-dimensional melting, in all cases stronger attraction was accompanied
by a lower melting density. Consequently, the effect of attraction on the
melting mechanism could not be separated from that of the density at which
melting occurs.

In this work, we introduce an alternative approach to examine the effects of
thermodynamic variables, potential softness, and attractive interactions on
the mechanism of two-dimensional melting.
The present analysis focuses on star polymers, which are macromolecules
composed of a central core with $f$ polymeric arms grafted onto it and
interact via an ultrasoft effective potential~\cite{Likos1998}. In a previous
publication, the effective potential of these polymers was computed in a
quasi-two-dimensional setting for various arm numbers and 
solvent qualities~\cite{Farimani2025}.
In this system, softness is controlled by the number of arms $f$, while
attraction is modulated by an additional parameter $\lambda \geq 0$, with 
$\lambda = 0$ corresponding to athermal solvents and solvent quality
worsening corresponding to increasing $\lambda$. Strengthening the
monomer-monomer attractions via
$\lambda$ raises the melting density, in contrast to temperature-tuned
attraction, which typically lowers it, so that the two effects can be
separated. The studied system represents a \textit{physically derived} ultrasoft
model, rather than an idealized potential, and is accessible to experiments.
Large-scale numerical simulations show the same two-step melting
scenario throughout the investigated attraction range, with broader
hexatic windows at higher melting densities, akin to the effects 
that quenched disorder has on hexatic phase stability~\cite{deutschlaender:prl:2013} . Comparisons of defect
populations and bare elasticity connect this variation to the
microscopic conditions of melting. KTHNY theory predicts a universal
square-root density--exponent relation near the liquid--hexatic
boundary, with a nonuniversal amplitude set by the density
dependence of the initial couplings.
 \begin{figure*}
    \centering
    \includegraphics[width=1\textwidth]{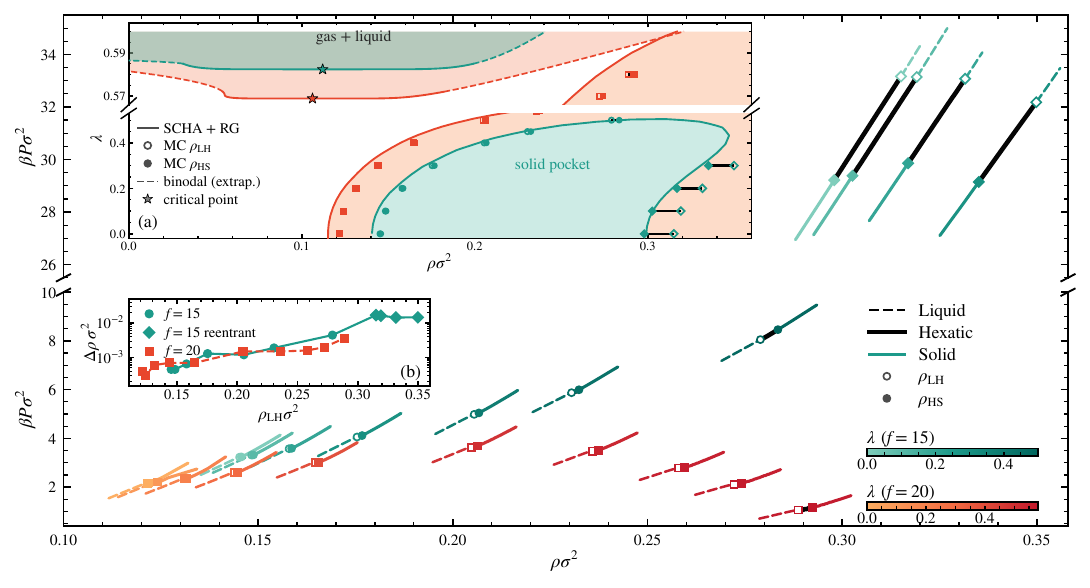}
    \caption{
    Continuous melting of two-dimensional star polymers with tunable
    attraction.
    Main panel: pressure $P$ versus density $\rho$ for $f=15$ (teal)
    and $f=20$ (red), with darker shades indicating larger $\lambda$.
    Dashed, solid, and thick black curves denote liquid, solid, and
    hexatic states, respectively.
    (a) Phase diagram for $f=15$ (teal) and $f=20$ (orange).
    Solid curves show theoretical predictions from the companion
    article~\cite{FarimaniLikosCompanion}, and open symbols represent
    Monte Carlo melting points. Dashed curves indicate extrapolated
    binodals, and stars
    mark critical points. 
    (b) Hexatic width $\Delta\rho$ versus the liquid--hexatic
    transition density $\rho_{\mathrm{LH}}$. Circles and squares
    denote conventional melting for $f=15$ and $f=20$, respectively;
    diamonds denote reentrant melting for $f=15$.
    }
    \label{fig:eos}
\end{figure*}

We have performed extensive Monte Carlo simulations of two-dimensional star polymers with $f = 15$ and $f = 20$, 
and solvent quality parameter $\lambda \in [0.0, 0.6)$. At the athermal limit, $\lambda=0$, the effective interaction
is purely repulsive and entropic; increasing $\lambda$ reduces solvent
quality and enhances attraction. The effective pair potential is
\begin{equation}
\frac{V(r,f,\lambda,\alpha)}{k_B T}
=
V_0(r,f,\alpha)
-f^2\lambda\,A(\lambda)\exp[-\kappa(\lambda)\,r/\sigma],
\label{eq:veff}
\end{equation}
with the repulsive contribution
\begin{equation}
V_0(r,f,\alpha)
=
\frac{2+9f^2}{24}
\begin{cases}
-\ln(r/\sigma)+\alpha, & r<\sigma, \\[6pt]
\alpha\exp\!\left[\dfrac{1-r^2/\sigma^2}{2\alpha}\right],
& r\ge\sigma.
\end{cases}
\label{eq:v0}
\end{equation}
Here, $\sigma$ is a mesoscopic length scale which, for two-dimensional 
star polymers coincides with the gyration radius $R_g$ of the 
macromolecules.
Representative potentials and details on the functional form of the
parameters
$\alpha(f,\lambda), A(\lambda)$, and $\kappa(\lambda)$ are 
provided in the Supplementary
Information.

The simulations were performed in the canonical ensemble with
$N=256^2$ particles in a periodic rectangular box of aspect ratio
$L_x/L_y=\sqrt{3}/2$, commensurate with a triangular lattice.
The number density is $\rho=N/(L_xL_y)$, with state points up to
$\rho\sigma^2\simeq0.356$. Lengths and energies are measured in
units of $\sigma$ and $k_BT$, respectively.

The liquid, hexatic, and solid phases are defined using bond-orientational and translational order parameters, $g_6(r)$ and $c_G(r)$, respectively.
\begin{equation}
    g_6(r) = \langle \psi_6(\mathbf{r}_j) \psi_6^*(\mathbf{r}_k) \rangle, c_G(r) = \langle \exp(\mathrm{i}\mathbf{G} \cdot (\mathbf{r}_j - \mathbf{r}_k)) \rangle,
\end{equation}
where $\psi_6(\mathbf{r}_j) = \frac{1}{n_j} \sum_{k=1}^{n_j} \exp(\mathrm{i}6 \theta_{jk})$ is the local bond-orientational order parameter, 
$n_j$ is the number of nearest neighbors of particle $j$, based on the Voronoi tessellation, $\theta_{jk}$ is the angle between the bond connecting particles $j$ and $k$ and a reference axis,
 and $\mathbf{G}$ is a reciprocal lattice vector of the triangular lattice;
 moreover, $r = |\mathbf{r}_j - \mathbf{r}_k|$ is the distance between particles $j$ and $k$.
 In the hexatic phase, $g_6(r)\sim r^{-\eta_6}$; the operational
liquid--hexatic boundary is the fitted $\eta_6=1/4$ crossing.
The corresponding translational threshold is $\eta_G=1/3$.
Phase criteria and their finite-range interpretation are summarized
in the Supplemental Material~\cite{SM}.
 \begin{figure*}
    \includegraphics[width=\linewidth]{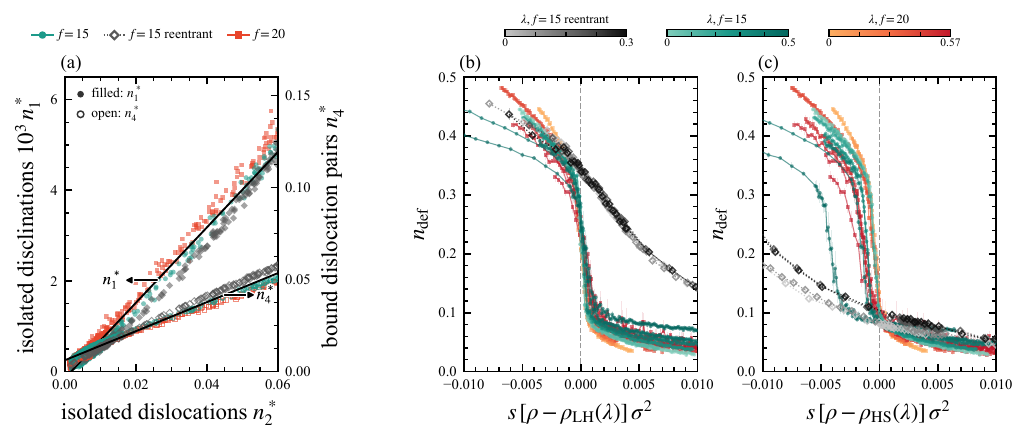}
    \caption{(a) Defect populations $n_1^\ast$ and $n_4^\ast$
    versus $n_2^\ast$; (b) and (c): total defect population per particle,
    $n_{\mathrm{def}}=n_1+2n_2+4n_4$, versus density relative to
    the liquid--hexatic and hexatic--solid boundaries, respectively. 
    Here, $s = +1$ for conventional melting and $s = -1$ for reentrant melting.}
    \label{fig:defects}
\end{figure*}

The phase diagram in inset~(a) of Fig.~\ref{fig:eos} shows how the
solid region evolves with density and attraction strength. For
$f=15$, the solid occupies a finite density interval, bounded by
conventional melting at low density and reentrant melting at high
density. Increasing $\lambda$ shifts both melting boundaries to
higher densities. The conventional melting density also increases
with $\lambda$ for $f=20$. Gas--liquid coexistence at stronger
attraction is included to place these melting boundaries within
the broader phase diagram.
The pressure curves in the main panel resolve the narrow hexatic
interval separating the liquid and solid branches. Upon compression,
the conventional transition follows the sequence
liquid--hexatic--solid, and reentrant melting follows
solid--hexatic--liquid. All investigated melting transitions follow
the KTHNY pathway, with no evidence of a first-order transition.
Thus, the intermediate hexatic phase persists even in the presence
of attractive interactions.
Inset~(b) of Fig.~\ref{fig:eos} quantifies this interval through the hexatic width
$\Delta\rho$, defined as the density range between the liquid--hexatic
and hexatic--solid boundaries. The width generally increases with
the liquid--hexatic transition density $\rho_{\mathrm{LH}}$, with
broader intervals along the reentrant branch. Attraction shifts
the transition densities
while preserving the KTHNY pathway and the hexatic phase, in
contrast to previous reports~\cite{LiCiamarra2020,Toledano2021}. The hexatic phase is narrow during conventional melting at weak
attraction, but reaches intervals approaching $10k_BT/\sigma^2$
in pressure and $0.02/\sigma^2$ in density at higher melting
densities. Reentrant melting produces broad windows even at weak
attraction, making the intermediate phase accessible over a
substantially broad density interval.
 \begin{figure*}
  \includegraphics[width=\linewidth]{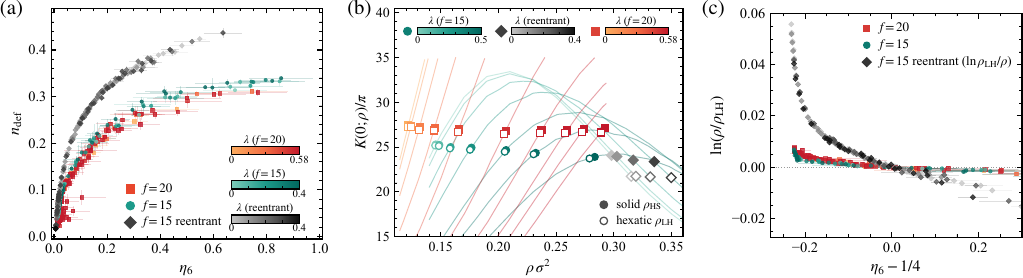}
  \caption{
    (a) Total defect population per particle versus fitted $\eta_6$.
    (b) Bare Young modulus $K(0)/\pi$ versus density, with symbols
    at the two melting boundaries.
    (c) Signed logarithmic density distance $t=s\ln(\rho/\rho_{\rm LH})$
    versus fitted $\eta_6-\tfrac14$, with $s=+1$ for conventional
    and $s=-1$ for reentrant melting. For $t>0$,
    Eq.~(\ref{eq:density}) gives the quadratic hexatic-side density dependence.
  }
    \label{fig:universality}
\end{figure*}

We introduce a minimal stochastic description of the defect
populations, denoting the populations per particle of isolated disclinations,
isolated dislocations, and bound dislocation pairs by $n_1$, $n_2$,
and $n_4$, respectively. At time scales set by the diffusion time $\tau_D$ of the defects, their mean populations evolve with time $\tau \equiv t/\tau_D$ 
according to:
\begin{equation}
\begin{aligned}
\partial_\tau n_1 &=
\alpha_0-\alpha_1 n_1-2\alpha_{12}n_1+2\alpha_{21}n_2,\\
\partial_\tau n_2 &=
\alpha_{12}n_1-\alpha_{21}n_2-2\alpha_{24}n_2
+2\alpha_{42}n_4,\\
\partial_\tau n_4 &=
\alpha_{24}n_2-\alpha_{42}n_4.
\end{aligned}
\end{equation}
Here, $\alpha_0$ and $\alpha_1 n_1$ describe disclination creation
and annihilation, while the remaining terms describe reversible
binding between defect species. The factors of two account for
the two constituents involved in each binding or dissociation event.
Although binding is a two-body process, a constant-coefficient
mass-action model would predict $n_4\propto n_2^2$.
Our linear binding terms describe effective population
exchange under the proximity-based identification of composite
defects. Assuming that the effective capture radius scales with the mean
defect separation, $\ell/a\sim n_2^{-1/2}$, gives
$n_2^2(\ell/a)^2\propto n_2$, where $a$ is a microscopic
particle-spacing scale. This capture-area approximation motivates
a first-order exchange term.
The same argument applies to disclination binding.

At steady state, $\partial_\tau n_i = 0$ holds and these equations yield:
\begin{equation}
n_1^*=\frac{\alpha_0}{\alpha_1},
\qquad
n_2^*=\frac{\alpha_{12}}{\alpha_{21}}\,n_1^*,
\qquad
n_4^*=\frac{\alpha_{24}}{\alpha_{42}}\,n_2^*.
\end{equation}
Figure~\ref{fig:defects}(a) supports these linear steady-state
proportionalities. Having established the ratios
between the populations of the different defect species, we
henceforth use the total defect density,
$n_{\mathrm{def}}=n_1+2n_2+4n_4$.

The persistence of the hexatic phase with increasing attraction
contrasts with studies in which attraction promotes discontinuous
melting~\cite{LiCiamarra2020,Toledano2021}. The importance of melting
density is, however, consistent with the density-dependent melting
scenarios reported for other systems with soft
interactions~\cite{Zu2016}. To connect these observations, we examine
the topological defects underlying the transitions.

Panels (b) and (c) of Fig.~\ref{fig:defects} show the defect
populations per particle for $f=15$ and $f=20$, plotted against
density relative to each transition. At a given boundary, the
defect populations take approximately the same values across the
studied melting densities, potential softnesses, and attraction
strengths for conventional melting, with slightly higher values
for reentrant melting.
On moving from liquid toward solid, the defect populations decrease
more rapidly near the liquid--hexatic transition than within the
liquid, before their decay slows near the hexatic--solid boundary.
Because the populations at the two boundaries are approximately
fixed for each defect type, a more gradual variation between them
corresponds to a wider hexatic interval. This variation becomes
more gradual at higher melting densities, with the slowest change
observed along the reentrant branch. These results associate wider
hexatic intervals with a more gradual variation of defect populations
at higher melting densities. Attraction shifts the transition
densities, while the comparison between branches points to the role
of microscopic initial conditions in setting the density response.

 Conventional melting follows an approximately common defect--order
curve in Fig.~\ref{fig:universality}(a), whereas the reentrant
branch contains more defects at comparable 
values of $\eta_6$. A related
connection between structure and defect populations was reported
for nonequilibrium colloidal melting~\cite{vyas2026two}. In the
thermodynamic hexatic, the renormalized disclination fugacity
vanishes; the microscopic defect populations retain the influence
of the initial couplings. The bare Young modulus in
Fig.~\ref{fig:universality}(b) provides an elastic indicator of
these microscopic differences, although translational elasticity
alone does not determine the disclination fugacity.

Near a continuous liquid--hexatic transition, KTHNY theory predicts
a square-root approach of the long-distance orientational exponent
to $\eta_c=1/4$~\cite{Kosterlitz1974,NelsonHalperin1979}.
Define $t=s\ln(\rho/\rho_{\mathrm{LH}})$, with $s=+1$ for
conventional melting and $s=-1$ for reentrant melting, so that
$t>0$ points into the hexatic phase. For a generic crossing of the
critical trajectory,
\begin{equation}
    \eta_c-\eta_{6,R}\simeq\sqrt{\frac{t}{C_H}},
    \qquad C_H=\frac{4}{c_1}>0.
    \label{eq:density}
\end{equation}
The exponent $1/2$ is universal; the amplitude $C_H$ depends on
how the initial stiffness and fugacity change with density.
In the Supplemental Material~\cite{SM} we derive an
expression for $c_1$ as the density derivative
of the RG trajectory invariant and describe the adopted
$\eta_6=1/4$ crossing criterion and finite-scale corrections. To express the
stiffness and core-energy contributions explicitly, define
$\mathcal K_{A,0}=K_A(0;\rho)/(k_BT)$ and the effective core free energy
$\varepsilon_0=-\ln y_0$, with the bare fugacity $y_0$. 
At fixed temperature,
$\eta_0=18/(\pi\mathcal K_{A,0})$, resulting into 
the expression:
\begin{equation}
    c_1=\left[\left(\frac12-2\eta_0\right)
                \frac{\mathrm{d}\ln\mathcal K_{A,0}}{\mathrm{d}t}
          +2\pi^2y_0^2\frac{\mathrm{d}\varepsilon_0}{\mathrm{d}t}\right]_{t=0}.
    \label{eq:SI:c1_stiffness_core}
\end{equation}
On the critical trajectory with nonzero initial fugacity,
$\eta_0<1/4$, so the stiffness coefficient is positive. For
otherwise comparable initial couplings, a faster increase of the
bare Frank stiffness or core free energy on moving into the
hexatic phase increases its positive contribution to $c_1$.
Since $C_H=4/c_1$, this reduces the density interval required for
a given change in orientational order.

This amplitude connects microscopic elasticity to the density
interval occupied by a given range of orientational exponents.
A larger positive stiffness or core-energy contribution to $c_1$
gives a smaller $C_H$ and a narrower interval; a more gradual
microscopic response broadens it. For narrow intervals,
$\Delta\rho\simeq\rho_{\mathrm{LH}}\Delta t$, so the absolute
width also contains the melting-density scale. The slopes of
$K(0)$ in Fig.~\ref{fig:universality}(b) provide the elastic
comparison between branches, while the plot 
in Fig.~\ref{fig:universality}(c) resolves the
corresponding density--exponent curves. The common KTHNY critical
law thus accommodates different density scales through the
nonuniversal amplitude $C_H$.
 
Attraction shifts the melting boundaries of two-dimensional star
polymers while preserving the two-step KTHNY pathway. The hexatic
interval broadens at higher melting densities and where defect
populations vary more gradually. KTHNY theory predicts the
universal square-root approach of the orientational exponent to
$1/4$, while the density dependence of the bare stiffness and
fugacity sets its nonuniversal amplitude. This connects the
microscopic elastic response to the density interval over which
hexatic order evolves: a steeper projected change of the initial
couplings compresses that interval, whereas a gentler response
allows a broader hexatic phase.
 
\begin{acknowledgments}
 We acknowledge support from the European Union (Horizon-MSCA-Doctoral  Networks) through the project QLUSTER (HORIZON-MSCA-2021-DN-01-GA101072964).
The calculations were performed at the Austrian Scientific Cluster (ASC).
\end{acknowledgments}

\end{document}


\title{Supplemental Material for\\
       ``One Melting Scenario, Different Manifestations: 
KTHNY in Two-Dimensional Star Polymers''}

\author{Reyhaneh A. Farimani}
\affiliation{Faculty of Physics, University of Vienna, Boltzmanngasse 5, 1090 Vienna, Austria}

\author{Christos N. Likos}
\affiliation{Faculty of Physics, University of Vienna, Boltzmanngasse 5, 1090 Vienna, Austria}

\maketitle
\section{Star polymers and the effective pair potential}
\label{sm:potential}

\begin{figure}
  \centering
  \includegraphics[width=0.7\linewidth]{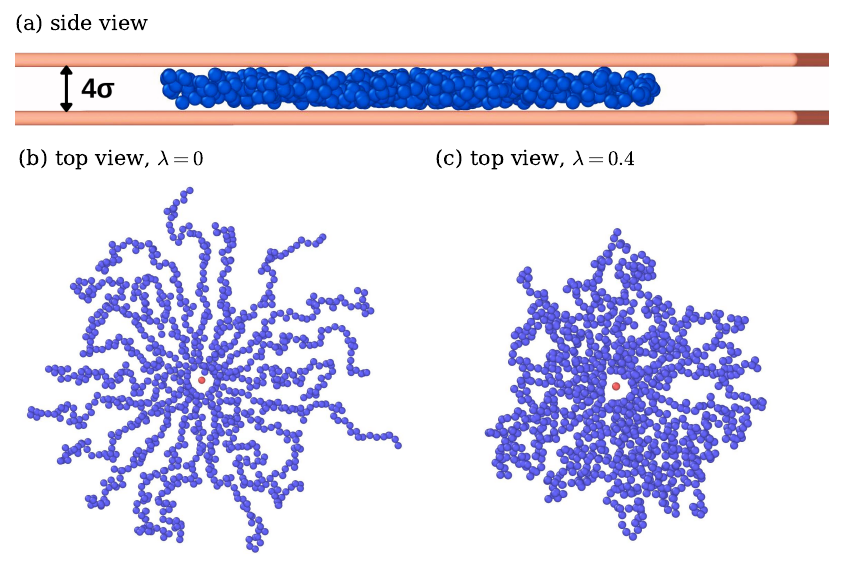}
  \caption{Monomer-resolved snapshots of confined star polymers with
  $N=50$ monomers per arm. (a) Side view showing the slit confinement,
  with wall separation equal to four monomer diameters.
  (b) and (c): Top views of an $f=20$ star at $\lambda=0$ and $0.4$,
  respectively. Arm monomers are blue and the core is red.}
  \label{fig:SI:snap}
\end{figure}

We model each star polymer as a point particle interacting through the
effective pair potential derived in Ref.~\citenum{Farimani2025}.
The underlying monomer-resolved model consists of stars with $f$ arms
of $N=50$ monomers, confined between repulsive walls separated by
four monomer diameters, making their conformations effectively
two-dimensional, see Fig.~\ref{fig:SI:snap}. Solvent quality is controlled
implicitly by a parameter $\lambda$ that scales the attractive part
of the monomer--monomer interaction: $\lambda=0$ corresponds to
athermal conditions, while increasing $\lambda$ worsens the solvent
quality \cite{Huissmann2009}. Below, lengths are expressed in units of
the radius of gyration $R_g$ of an isolated star at the same $f$ and
$\lambda$.

The effective interaction $V(r)$ 
between two star polymers at center-to-center distance 
$r$
combines an entropic repulsion with a
solvent-mediated attraction. The repulsion is logarithmic at short
distances, with the exact two-dimensional amplitude
$(2+9f^2)/24$ \cite{Benhamou2003,Egorov2013}, and is continued by a
Gaussian tail controlled by $\alpha$. The attraction is represented
by an exponential term proportional to $f^2\lambda$. With
$X=d/R_g$, the potential reads as
\begin{equation}
\frac{V(X,f,\lambda,\alpha)}{k_{\rm B}T} = \frac{V_0(X,f,\alpha)}{k_{\rm B}T} - f^2\lambda A(\lambda)e^{-\kappa(\lambda)X},
\label{eq:SI:veff}
\end{equation}
where the $\lambda = 0$, repulsive part of the 
interaction is given by the expression:
\begin{equation}
\frac{V_0(X,f,\alpha)}{k_{\rm B}T}
= 
\frac{2+9f^2}{24}
\begin{cases}
-\ln X+\alpha, & \mathrm{for}\,\,X<1,\\[2pt]
\alpha\exp\!\left[\dfrac{1-X^2}{2\alpha}\right], & \mathrm{for}\,\, X\ge 1.
\end{cases}
\label{eq:SI:v0}
\end{equation}
The potential and its first derivative are continuous at $X=1$.
In the main text, $\sigma\equiv R_g$, so that $X=r/\sigma$.

\begin{figure}
  \centering
  \includegraphics[width=0.6\linewidth]{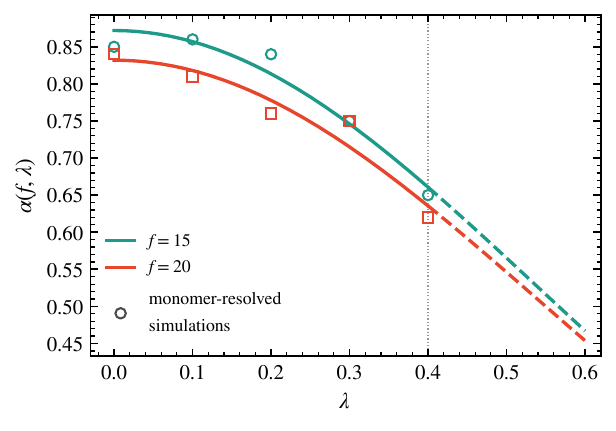}
  \caption{Repulsive-tail parameter $\alpha(f,\lambda)$,
  Eq.~(\ref{eq:SI:alpha}), for $f=15$ and $20$.
  Solid lines indicate the fitted range $\lambda\le0.4$;
  dashed lines show the extrapolation to $\lambda=0.6$.
  The vertical dotted line marks the fitting boundary.
  Symbols are the values measured from monomer-resolved simulations
  (circles $f=15$, squares $f=20$) to which the curves are fitted.}
  \label{fig:SI:alpha}
\end{figure}

The attractive contribution was parametrized using effective forces
measured in monomer-resolved simulations of two stars held at fixed
core separations. Fits for different $\lambda$ yield the
linear parametrizations \cite{Farimani2025}
\begin{equation}
A(\lambda)=2.27-1.49\lambda,
\qquad
\kappa(\lambda)=6.56-7.61\lambda.
\label{eq:SI:Akappa}
\end{equation}
Because the weak forces at large separations do not reliably constrain
the repulsive tail, $\alpha$ was determined by matching the radial
distribution functions of the monomer-resolved and coarse-grained
models at the low density $\varrho=0.05$. Its dependence on solvent
quality is described by
\begin{equation}
\alpha(f,\lambda)
=
\alpha_0(f)\exp\!\left(-\frac{\lambda^2}{2s_f^2}\right),
\label{eq:SI:alpha}
\end{equation}
with $(\alpha_0,s_f)=(0.872,0.537)$ for $f=15$ and
$(0.832,0.545)$ for $f=20$. These fits were obtained for
$\lambda\le0.4$ and are extrapolated to $\lambda=0.6$, 
see Fig.~\ref{fig:SI:alpha}.

\begin{figure}
  \centering
  \includegraphics[width=\linewidth]{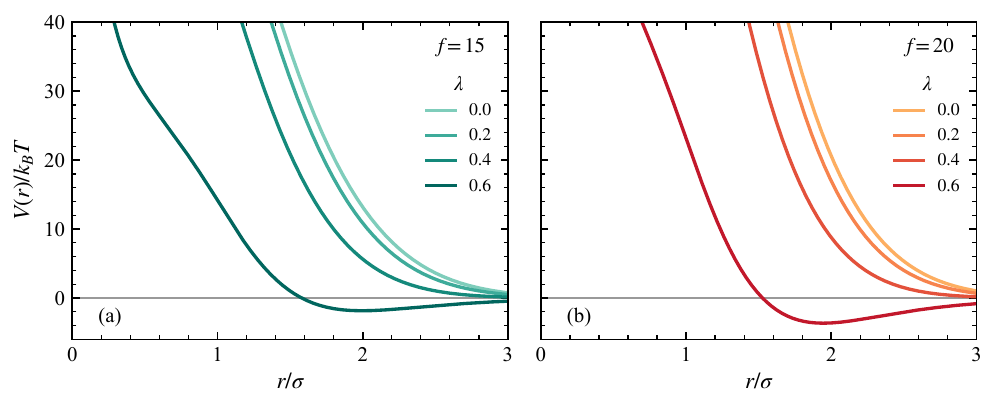}
  \caption{Effective pair potential,
  Eq.~(\ref{eq:SI:veff}), for (a) $f=15$ and (b) $f=20$ at
  $\lambda=0$, $0.2$, $0.4$, and $0.6$ (light to dark), with
  $\sigma\equiv R_g$. The horizontal line marks zero energy.
  A shallow attractive well develops at $\lambda=0.6$.}
  \label{fig:SI:potential}
\end{figure}

With these density-independent parameters, the effective potential
reproduces the monomer-resolved radial distribution functions from
the dilute regime up to 
$\rho\sigma^2 \simeq 0.3$ \cite{Farimani2025}. In 
Fig.~\ref{fig:SI:potential} we show the potentials used in this work:
increasing $\lambda$ shortens the repulsive tail and enhances the
solvent-mediated attraction, producing a shallow attractive well
near $r\simeq2\sigma$ at $\lambda=0.6$.

\section{Simulation methods and protocols}
\label{sm:methods}

We sampled the bulk phase behavior using Metropolis Monte Carlo (MC)
simulations in the canonical ($NVT$) ensemble, implemented in an
MPI-parallelized C++ code. Each system contains $N=2^{16}=65\,536$ particles
interacting via Eq.~(\ref{eq:SI:veff}) in a periodic rectangular box
with aspect ratio $L_x:L_y=\sqrt3:2$, commensurate with a triangular
lattice. Lengths and energies are measured in units of
$\sigma\equiv R_g$ and $k_{\rm B}T$, respectively, and the number
density is $\rho=N/(L_xL_y)$. Trial moves consist of single-particle
displacements, with the maximum displacement adjusted with density
to keep the acceptance rate above $80\%$.
Simulations were initialized from random configurations, with
selected state points also initialized as triangular crystals
to check for dependence on the initial condition.

Density scans at fixed $\lambda$ cover the conventional branch for
$0\le\lambda\le0.59$ ($f=20$) and $0\le\lambda\le0.56$ ($f=15$).
The spacing is $\Delta\rho\sigma^2=10^{-4}$, increasing to
$(3\text{--}10)\times10^{-4}$ at the largest $\lambda$.
For the reentrant $f=15$ branch, scans cover
$0\le\lambda\le0.3$ and $0.288\le\rho\sigma^2\le0.356$.
The initial spacing of $(1\text{--}2)\times10^{-3}$ was refined
to $3\times10^{-4}$ and locally to $10^{-4}$ near the transitions.
State points were sampled using up to five independent replicas;
some have fewer usable replicas.
Production runs reach $(4\text{--}8)\times10^6$ steps per particle.

Structural observables are evaluated using the final $10\%$
of production: $g_6(r)$ is averaged over this window,
$c_G(r)$ is computed from the last frame, and defect statistics
use up to three frames per replica. Nearest neighbors are
defined by Voronoi tessellation. The pressure is calculated
from the virial and averaged after discarding the initial
$30\%$ segment. Results are then averaged across replicas,
with error bars indicating their standard deviation, except
for pressure, where the standard error of the mean is reported.
Correlation exponents are fitted to the replica-averaged
correlation functions, as described in the
following section.

\section{Phase identification: orientational and translational order}
\label{sm:phaseid}

The local bond-orientational and translational correlation functions
are defined in the main text. The KTHNY phase criteria distinguish
long-range orientational order with algebraic translational order
in the solid, algebraic orientational order with short-range
translational order in the hexatic, and short-range order in both
correlations in the liquid \cite{NelsonHalperin1979}.
The limiting algebraic exponents are $\eta_6=1/4$ at the
liquid--hexatic boundary and $\eta_G=1/3$ at the hexatic--solid
boundary. In finite systems these thresholds are applied to
fitted correlation functions and interpreted together with their
algebraic or exponential decay behavior.

\begin{figure*}
  \centering
  \includegraphics[width=\linewidth]{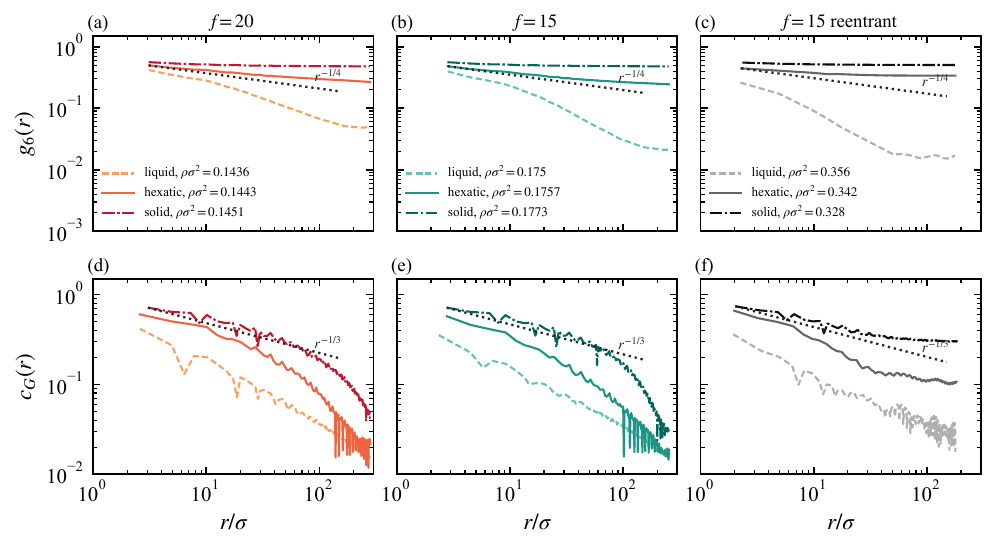}
  \caption{Bond-orientational correlation $g_6(r)$ (top) and
    translational correlation $c_G(r)$ (bottom) at $\lambda=0.3$:
    (a,d)~$f=20$ and (b,e)~$f=15$ on the conventional branch,
    (c,f)~$f=15$ on the reentrant branch. Each panel shows a liquid
    (dashed), hexatic (solid line), and solid (dash-dotted) state point
    at the densities given in the legends, between the transition
    densities $\rho_{\mathrm{LH}}\sigma^2=0.1440$, $0.1754$, $0.3499$
    and $\rho_{\mathrm{HS}}\sigma^2=0.1447$, $0.1767$, $0.3351$.
    Curves are the envelopes of the local maxima of the
    replica-averaged correlations, starting at the first neighbor
    shell. Dotted lines are the KTHNY bounds $r^{-1/4}$ for $g_6$ and
    $r^{-1/3}$ for $c_G$.}
  \label{fig:SI:correlations}
\end{figure*}

\begin{figure*}
  \centering
  \includegraphics[width=\linewidth]{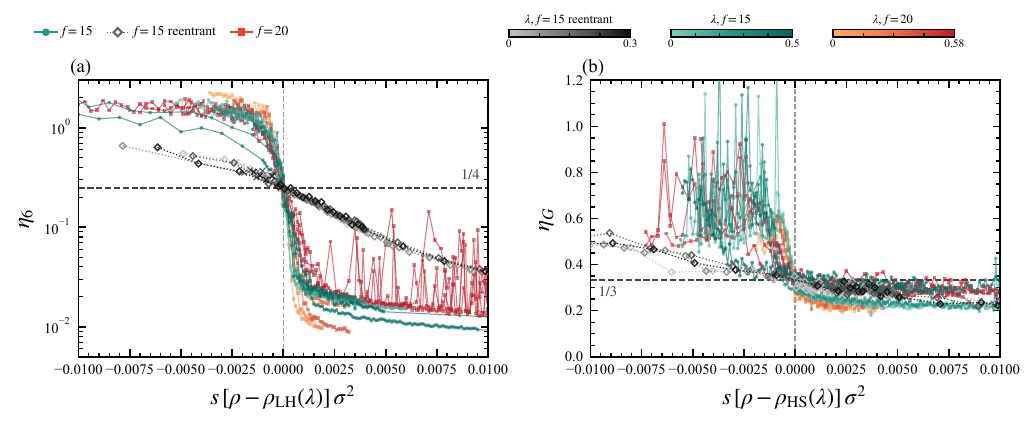}
  \caption{Fitted exponents for all state points and $\lambda$.
    (a)~$\eta_6$ versus the density distance from the liquid--hexatic
    boundary and (b)~$\eta_G$ versus the distance from the
    hexatic--solid boundary, with $s=+1$ for conventional and $s=-1$
    for reentrant melting, so that the ordered side lies at positive
    abscissa on every branch. Dashed horizontal lines mark the KTHNY thresholds
    $\eta_6=1/4$ and $\eta_G=1/3$. Colors encode $\lambda$ within each
    branch. Crosses mark reentrant state points with production runs
    shorter than $2\times10^6$ steps, which are excluded from the
    determination of the transition densities.}
  \label{fig:SI:exponents}
\end{figure*}

\begin{figure*}
  \centering
  \includegraphics[width=\linewidth]{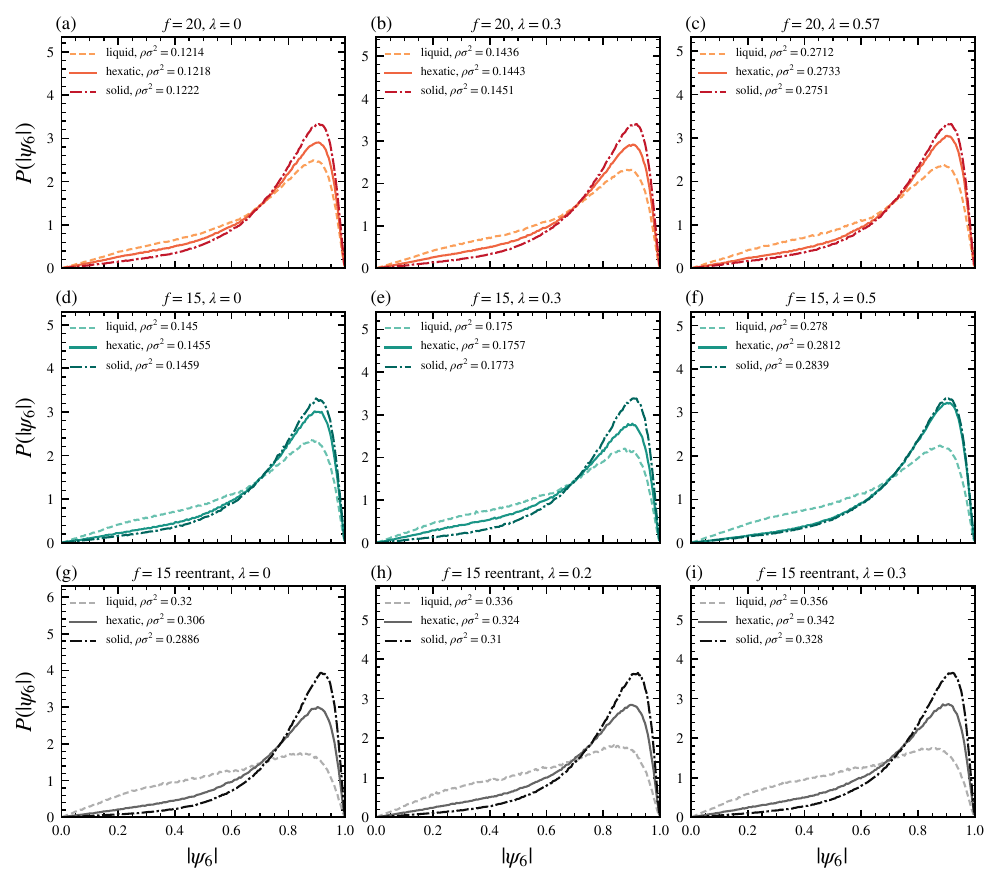}
  \caption{Distribution of the local bond-orientational order
    $|\psi_6(j)|$, with $\psi_6(j)$ computed over the Voronoi neighbors
    of particle $j$, for (a--c)~$f=20$ at $\lambda=0$, $0.3$, $0.57$,
    (d--f)~$f=15$ at $\lambda=0$, $0.3$, $0.5$ on the conventional
    branch, and (g--i)~$f=15$ at $\lambda=0$, $0.2$, $0.3$ on the
    reentrant branch. Each panel shows a liquid (dashed), hexatic (solid
    line), and solid (dash-dotted) state point at the densities given in
    the legends ($N=65536$). Distributions are pooled over particles,
    over the trailing $80\%$ of each trajectory (at most 20 frames per
    replica), and over 4--5 replicas.}
  \label{fig:SI:local_psi6}
\end{figure*}

\begin{figure*}
  \centering
  \includegraphics[width=\linewidth]{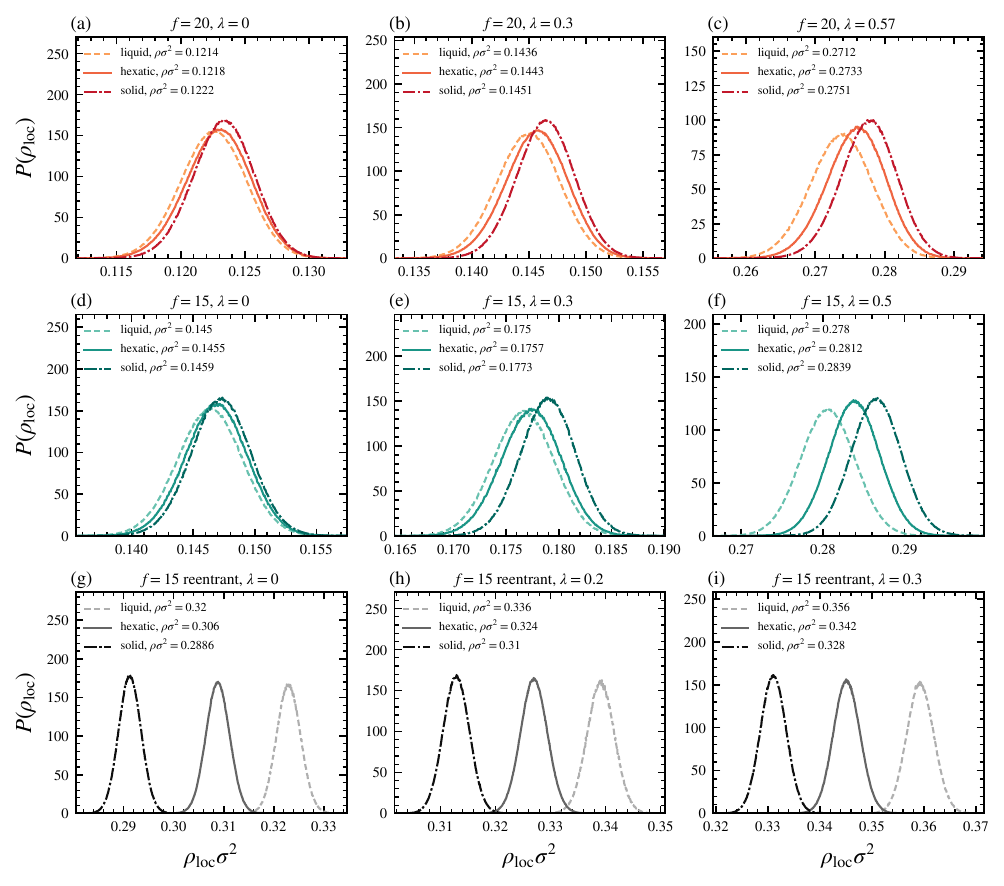}
  \caption{Distribution of the local density $\rho_{\mathrm{loc}}$ for
    the state points of Fig.~\ref{fig:SI:local_psi6}, panels arranged in
    the same way. $\rho_{\mathrm{loc}}$ is the number of particles within
    a disk of radius $9\sigma$ around $10^5$ random points per frame,
    divided by the disk area, with particles counted fractionally
    across the disk edge (diameter $3\sigma$); this convention shifts all
    distributions by about $1\%$ above the nominal density.}
  \label{fig:SI:local_density}
\end{figure*}

\begin{figure*}
  \centering
  \includegraphics[width=\linewidth]{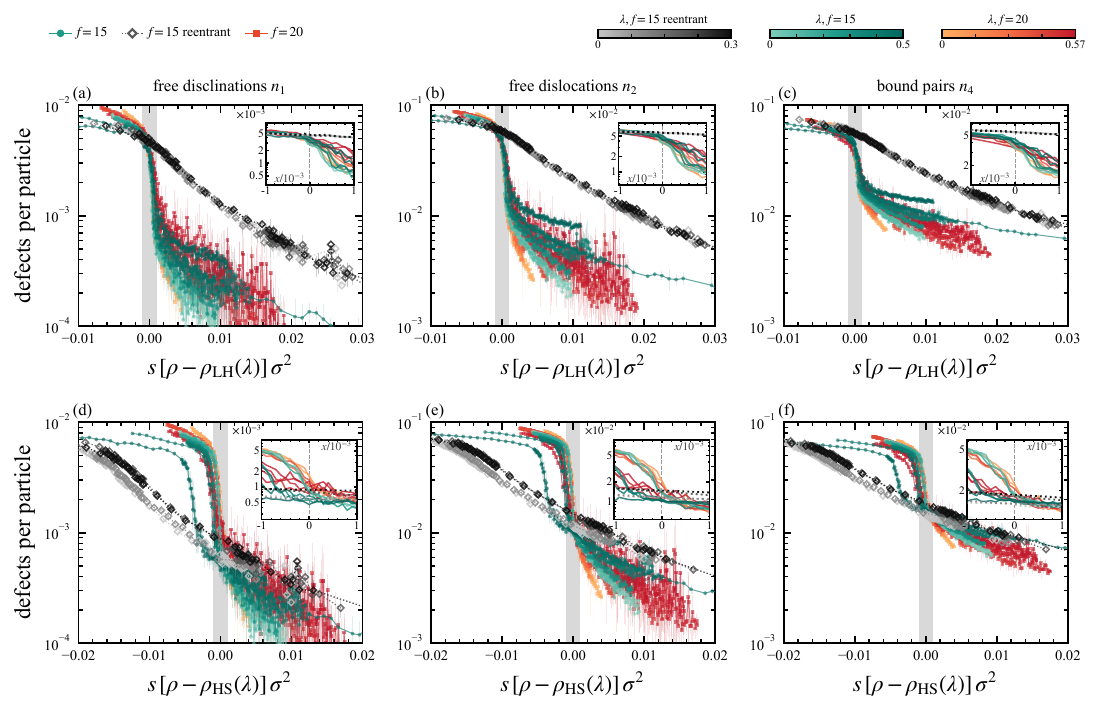}
  \caption{Defect populations per particle for (a,d)~isolated
    disclinations $n_1$, (b,e)~isolated dislocations $n_2$, and
    (c,f)~bound dislocation pairs $n_4$, versus density relative to
    (a--c)~the liquid--hexatic and (d--f)~the hexatic--solid boundary,
    for all $\lambda$. Circles: $f=15$; squares: $f=20$; open diamonds:
    reentrant $f=15$. The abscissa carries $s=+1$ for conventional and
    $s=-1$ for reentrant melting, so that the ordered side lies at
    positive values on every branch. Colors
    encode $\lambda$ within each branch. Insets enlarge the shaded
    window $|s(\rho-\rho_{\mathrm{LH,HS}})|\sigma^2\le10^{-3}$ on a linear scale. Error bars give the
    standard deviation across replicas.}
  \label{fig:SI:defect_species}
\end{figure*}

Fig.~\ref{fig:SI:correlations} shows representative correlation
functions at $\lambda=0.3$ for a liquid, a hexatic, and a solid state
point on each of the three melting branches. Within the fitting
ranges, $g_6(r)$ decays more slowly than $r^{-1/4}$ in the hexatic
while $c_G(r)$ decays faster than $r^{-1/3}$. In the solid, $g_6(r)$
saturates and $c_G(r)$ decays more slowly than $r^{-1/3}$. In the
liquid, both decay faster than these bounds.
The exponents are obtained from the replica-averaged correlation
functions (Fig.~\ref{fig:SI:exponents}). The distributions of the local bond-orientational order and of the
local density at the same type of state points are shown in
Figs.~\ref{fig:SI:local_psi6} and~\ref{fig:SI:local_density}. 
Fig.~\ref{fig:SI:defect_species} resolves the total defect population
of the main-text Fig.~2 into its three species: isolated
disclinations $n_1$, isolated dislocations $n_2$, and bound
dislocation pairs $n_4$.

\section{Universal KTHNY exponent and the microscopic density scale}
\label{sm:theory}

\subsection{Scale-dependent couplings and the trajectory invariant}

The disclination-unbinding sector of KTHNY theory describes the
hexatic--liquid transition \cite{Kosterlitz1974,NelsonHalperin1979}.

The coupled flow equations concern the scale-dependent dimensionless disclination fugacity $y(l;\rho)$ and the running orientational order exponent $\eta_6(l;\rho)$,
\begin{equation}
    \eta_6(l)=\frac{18k_BT}{\pi K_A(l;\rho)},
    \label{eq:SI:running_eta}
\end{equation}
with the Frank constant $K_A(l;\rho)$ and with the dimensionless length scale $l$ expressed as
\begin{equation}
    l = \ln\left(\frac{r}{a(\rho)}\right),
    \label{eq:SI:running_length}
\end{equation}
involving the lattice constant $a(\rho)$ given by
\begin{equation}
    a = \left(\frac{2}{\sqrt{3}\rho}\right)^{1/2}.
    \label{eq:SI:latticeconst}
\end{equation}
The leading-order flow in the normalization used here reads as
\begin{equation}
    \frac{\mathrm{d}\eta_6}{\mathrm{d}l}=2\pi^2y^2,
    \qquad
    \frac{\mathrm{d}y}{\mathrm{d}l}=\left(2-\frac{1}{2\eta_6}\right)y.
    \label{eq:SI:hexatic_rg}
\end{equation}
In the thermodynamic hexatic,
$y(l;\rho)\to 0$ and $\eta_6(l;\rho)\to\eta_{6,R}<\eta_c=1/4$ as 
$l\to \infty$.
Eliminating $l$ gives
\begin{equation}
    \frac{\mathrm{d}y^2}{\mathrm{d}\eta_6}
    =\frac{1}{\pi^2}\left(2-\frac{1}{2\eta_6}\right),
\end{equation}
and hence the trajectory invariant
\begin{equation}
    \mathcal I=F(\eta_6)-\pi^2y^2,
    \qquad F(\eta)=2\eta-\frac12\ln\eta,
    \label{eq:SI:rg_invariant}
\end{equation}
which is conserved within the displayed leading-order equations.
Its initial value at each density is
\begin{equation}
    \mathcal I_0(\rho)=F(\eta_0(\rho))-\pi^2y^2_0(\rho),
    \label{eq:SI:initial_invariant}
\end{equation}
where $\eta_0(\rho) \equiv \eta_6(0;\rho)$ and $y_0(\rho) \equiv y(0;\rho)$.

\subsection{Density coordinate and the universal square-root law}

In the simulation analysis, $\rho_{\mathrm{LH}}$ is the adopted
crossing of the fitted orientational exponent with $1/4$, using
one consistent fitting convention for the exponent and the
crossing. The density--exponent comparison uses crossings matched
to its fitted curves. The phase-diagram and shifted-density defect
plots retain the adopted campaign boundary tables; the small
conventional-branch differences introduced by refitting the
exponents are at most $10^{-4}\sigma^{-2}$ for the plotted points
and are treated as fitting-convention uncertainty.
The signed logarithmic density coordinate is
\begin{equation}
    t=s\ln\frac{\rho}{\rho_{\mathrm{LH}}},
    \qquad
    s=\begin{cases}
        +1,&\text{conventional melting},\\
        -1,&\text{reentrant melting}.
    \end{cases}
    \label{eq:SI:signed_density}
\end{equation}
Thus $t>0$ points into the hexatic phase. The critical-scaling
interpretation of the crossing identifies it with the separatrix,
$\mathcal I_0(\rho_{\mathrm{LH}})=\mathcal I_c=F(\eta_c)$.
Finite-size and fitting-window effects are systematic uncertainties
of this adopted boundary criterion, discussed below.

A generic density path crosses the separatrix smoothly, with
\begin{equation}
    \mathcal I_0(\rho)-\mathcal I_0(\rho_{\mathrm{LH}})
       =c_1t+O(t^2),\qquad c_1>0.
    \label{eq:SI:invariant_density}
\end{equation}
Differentiating Eq.~(\ref{eq:SI:initial_invariant}) gives
\begin{equation}
    c_1=s\rho_{\mathrm{LH}}
    \left[\left(2-\frac{1}{2\eta_0}\right)
                 \frac{\mathrm{d}\eta_0}{\mathrm{d}\rho}
          -2\pi^2y_0\frac{\mathrm{d}y_0}{\mathrm{d}\rho}\right]_{\rho_{\mathrm{LH}}}.
    \label{eq:SI:c1_initial}
\end{equation}
In the thermodynamic hexatic, $\mathcal I_0=F(\eta_{6,R})$.
Since $F'(\eta_c)=0$ and $F''(\eta_c)=8$, writing
$\delta=\eta_c-\eta_{6,R}>0$ yields
\begin{equation}
    \mathcal I_0-\mathcal I_c=4\delta^2+O(\delta^3).
    \label{eq:SI:invariant_expansion}
\end{equation}
Combining these results gives
\begin{equation}
    t=C_H\delta^2+O(\delta^3),
    \qquad C_H=\frac{4}{c_1},
    \label{eq:SI:density_quadratic}
\end{equation}
or equivalently,
\begin{equation}
    \eta_c-\eta_{6,R}
       =\sqrt{\frac{t}{C_H}}+O(t).
    \label{eq:SI:square_root}
\end{equation}
The square-root exponent $1/2$ is the universal KTHNY prediction.
The amplitude $C_H$ is nonuniversal and can vary with $f$,
$\lambda$, and the melting branch. A tangential crossing with
$c_1=0$ requires a different expansion of the density path.

\subsection{Bare-parameter slopes and the density interval}

Equation~(\ref{eq:SI:c1_initial}) relates the density scale directly
to the slopes of the microscopic couplings. To express the
stiffness and core-energy contributions explicitly, define
$\mathcal K_{A,0}=K_A(0;\rho)/(k_BT)$ and the effective core free energy
$\varepsilon_0=-\ln y_0$. At fixed temperature,
$\eta_0=18/(\pi\mathcal K_{A,0})$, and
Eq.~(\ref{eq:SI:c1_initial}) becomes
\begin{equation}
    c_1=\left[\left(\frac12-2\eta_0\right)
                \frac{\mathrm{d}\ln\mathcal K_{A,0}}{\mathrm{d}t}
          +2\pi^2y_0^2\frac{\mathrm{d}\varepsilon_0}{\mathrm{d}t}\right]_{t=0}.
    \label{eq:SI:c1_stiffness_core}
\end{equation}
On the critical trajectory with nonzero initial fugacity,
$\eta_0<1/4$, so the stiffness coefficient is positive. For
otherwise comparable initial couplings, a faster increase of the
bare Frank stiffness or core free energy on moving into the
hexatic phase increases its positive contribution to $c_1$.
Since $C_H=4/c_1$, this reduces the density interval required for
a given change in orientational order.

More explicitly, for $0\le\delta_1<\delta_2$ near the
liquid--hexatic boundary,
\begin{equation}
    \Delta t\simeq\frac{4}{c_1}(\delta_2^2-\delta_1^2),
    \qquad
    \Delta\rho\simeq\rho_{\mathrm{LH}}\Delta t.
    \label{eq:SI:interval_slope}
\end{equation}
A steep projected variation of the microscopic couplings
compresses this interval; a gentle variation broadens it.
The projection in Eq.~(\ref{eq:SI:c1_stiffness_core}) includes
both contributions, which can reinforce or oppose one another.
Thus it is their combined slope, rather than a stiffness value
alone, that sets the amplitude.

The computed bare Young modulus $K(0)$ measures translational
elasticity and enters the dislocation-core estimate
$E_c^{\mathrm{disl}}/(k_BT)=bK(0;\rho)$ used in the companion
study \cite{MendozaCoto2024,FarimaniLikosCompanion}.
Its slope provides an elastic indicator of the density variation
of microscopic defect energetics. A quantitative identification
with the initial Frank stiffness and disclination core free
energy requires a microscopic relation between these quantities.
The universal exponent and the amplitude--slope connection in
Eqs.~(\ref{eq:SI:square_root}) and (\ref{eq:SI:c1_stiffness_core})
are independent of that additional identification.

For the full logarithmic hexatic width
$W=s\ln(\rho_{\mathrm{HS}}/\rho_{\mathrm{LH}})>0$, the exact
conversion to density units is
\begin{equation}
    \Delta\rho=\rho_{\mathrm{LH}}|e^{sW}-1|
        \simeq\rho_{\mathrm{LH}}W\quad(W\ll1).
    \label{eq:SI:width_conversion}
\end{equation}
The same logarithmic interval therefore spans a larger absolute
density interval at a higher melting density. The amplitude
$C_H$ controls how much of that interval is needed to traverse a
specified range of $\eta_6$. Extending the quadratic response
across the resolved hexatic window gives an approximation for
its width that can be tested against the independently located
hexatic--solid boundary.

\subsection{Measured exponents and finite-scale corrections}

At any finite RG scale $l_f$ the invariant gives
\begin{equation}
\begin{split}
    \epsilon_{\mathrm{edge}}+c_1t+O(t^2)
      ={}&4\bigl(\eta_6(l_f)-\eta_c\bigr)^2
             -\pi^2y^2(l_f)\\
         &+O\bigl((\eta_6(l_f)-\eta_c)^3\bigr),
\end{split}
    \label{eq:SI:finite_scale}
\end{equation}
where
$\epsilon_{\mathrm{edge}}=\mathcal I_0(\rho_{\mathrm{LH}})-\mathcal I_c$
represents the systematic uncertainty in assigning the adopted
fitted crossing to the critical trajectory. It vanishes in the
critical-scaling limit of the boundary criterion. This is an
uncertainty in the definition of the adopted $\rho_{\mathrm{LH}}$;
no second transition density or density normalization is
introduced. The term $y^2(l_f)$ describes residual screening at
the observation scale, including the logarithmic corrections
characteristic of the marginal flow \cite{Hasenbusch2005}.
The asymptotic square-root law applies when these finite-scale
corrections are resolved or negligible.

For the measured exponents $\eta_{6,\mathrm{fit}}$, a quadratic
hexatic-side response with a linear liquid-side continuation can
be fitted as
\begin{equation}
    t\simeq
    \begin{cases}
        C_{H,\mathrm{fit}}(\eta_c-\eta_{6,\mathrm{fit}})^2,
            &\eta_{6,\mathrm{fit}}\le\eta_c,\\[3pt]
        -C_{L,\mathrm{fit}}(\eta_{6,\mathrm{fit}}-\eta_c),
            &\eta_{6,\mathrm{fit}}>\eta_c.
    \end{cases}
    \label{eq:SI:phenomenological_continuation}
\end{equation}
Both branches use the same adopted crossing, so $t_{\mathrm{fit}}=t$
by construction. The quadratic branch reflects the KTHNY
square-root cusp. The linear branch is a finite-interval
approximation in an effective exponent, since the isotropic
liquid has exponential asymptotic orientational correlations.
Fitting-window dependence and finite-size rounding determine
the range over which this two-branch representation describes
the measured curves.

The associated response
$\mathcal R=-\mathrm{d}t/\mathrm{d}\eta_{6,R}\simeq2C_H(\eta_c-\eta_{6,R})$
vanishes linearly on the hexatic side. It is distinct from the
inverse squared fugacity: on the critical trajectory,
$y^2\simeq4(\eta_6-\eta_c)^2/\pi^2$, while the terminal fugacity
is zero throughout the thermodynamic hexatic.